\documentclass[pdflatex,sn-mathphys-num]{sn-jnl}%

\usepackage{threeparttable}%
\usepackage{graphicx}%
\usepackage{multirow}%
\usepackage{amsmath,amssymb,amsfonts}%
\usepackage{amsthm}%
\usepackage{mathrsfs}%
\usepackage[title]{appendix}%
\usepackage{xcolor}%
\usepackage{colortbl}%
\definecolor{rowpink}{HTML}{FFDBEA}%
\definecolor{rowgray}{HTML}{EAEAEA}%
\usepackage{textcomp}%
\usepackage{manyfoot}%
\usepackage{booktabs}%
\usepackage{tabularx}
\usepackage{algorithm}%
\usepackage{algorithmicx}%
\usepackage{algpseudocode}%
\usepackage{listings}%
\usepackage{makecell}
\usepackage{array}
\usepackage{hyperref}
\usepackage{url}
\usepackage{mathrsfs}
\usepackage{placeins}
\usepackage{siunitx}

\hypersetup{
    colorlinks=true,
    allcolors=blue
}

\newcolumntype{Y}{>{\centering\arraybackslash}X}
\usepackage{caption} %

\theoremstyle{thmstyleone}%

\theoremstyle{thmstyletwo}%

\theoremstyle{thmstylethree}%

\begin{document}

\title{Routine colonoscopy images reveal a mucosal ageing phenotype associated with subsequent colorectal risk}

\author[1,2]{\fnm{Siyuan} \sur{Li}}%
\equalcont{These authors contributed equally to this work.}

\author[2,3]{\fnm{Yan} \sur{Zhu}}
\equalcont{These authors contributed equally to this work.}

\author[2,3]{\fnm{Jiaqi} \sur{Yuan}}
\equalcont{These authors contributed equally to this work.}

\author[2,3]{\fnm{Yifan} \sur{Qu}}
\author[4]{\fnm{Chenglang} \sur{Qian}}
\author[4]{\fnm{Sheng} \sur{Zhou}}
\author[4]{\fnm{Hao} \sur{Yang}}
\author[1,2]{\fnm{Ruijie} \sur{Yang}}
\author[1,2]{\fnm{Zeyu} \sur{Zou}}
\author[5]{\fnm{Lili} \sur{Ma}}%
\author[6]{\fnm{Huili} \sur{Wu}}
\author[7]{\fnm{Wei} \sur{Shao}}%
\author[8]{\fnm{Guoliang} \sur{Ye}}%
\author[9]{\fnm{Shujun} \sur{Wang}}%
\author[10]{\fnm{Ye} \sur{Wang}}%
\author[11]{\fnm{Biao} \sur{Shen}}%
\author[12]{\fnm{Yingqian} \sur{Duan}}%
\author[13,14,15]{\fnm{Yichi} \sur{Xu}}
\author[16,17]{\fnm{Yuan} \sur{Huang}}
\author[18,19]{\fnm{Xian} \sur{Yang}}

\author*[4]{\fnm{Chao} \sur{Zhao}}\email{czhao@fudan.edu.cn}

\author*[2,3]{\fnm{Quanlin} \sur{Li}}\email{li.quanlin@zs-hospital.sh.cn}

\author*[2,3]{\fnm{Pinghong} \sur{Zhou}}\email{zhou.pinghong@zs-hospital.sh.cn}

\author*[1,3,15,19]{\fnm{Shuo} \sur{Wang}}\email{shuowang@fudan.edu.cn}

\affil[1]{%
  \orgname{Digital Medical Research Center, School of Basic Medical Sciences, Fudan University},
  \orgaddress{\city{Shanghai}, \country{China}}}

\affil[2]{%
  \orgdiv{Endoscopy Centre and Endoscopy Research Institute},
  \orgname{Zhongshan Hospital, Fudan University},
  \orgaddress{\city{Shanghai}, \country{China}}}

\affil[3]{%
  \orgname{Shanghai Collaborative Innovation Center of Endoscopy},
  \orgaddress{\city{Shanghai}, \country{China}}}

\affil[4]{%
  \orgname{Key Laboratory of Medical Molecular Virology, School of Basic Medical Sciences, Fudan University},
  \orgaddress{\city{Shanghai}, \postcode{200032}, \country{China}}}

\affil[5]{%
  \orgname{Zhongshan Hospital, Fudan University (Xiamen)},
  \orgaddress{\city{Xiamen}, \country{China}}}

\affil[6]{%
  \orgname{Zhengzhou Central Hospital Affiliated to Zhengzhou University},
  \orgaddress{\city{Zhengzhou}, \country{China}}}

\affil[7]{%
  \orgname{Zhejiang Putuo Hospital},
  \orgaddress{\city{Putuo}, \country{China}}}

\affil[8]{%
  \orgname{The First Affiliated Hospital of Ningbo University},
  \orgaddress{\city{Ningbo}, \country{China}}}

\affil[9]{%
  \orgname{Affiliated Cixi Hospital, Wenzhou Medical University},
  \orgaddress{\city{Cixi}, \country{China}}}

\affil[10]{%
  \orgname{Tianjin First Central Hospital},
  \orgaddress{\city{Tianjin}, \country{China}}}

\affil[11]{%
  \orgname{Wusong Branch of Zhongshan Hospital, Fudan University},
  \orgaddress{\city{Shanghai}, \country{China}}}

\affil[12]{%
  \orgname{Shigatse People's Hospital},
  \orgaddress{\city{Shigatse}, \country{China}}}

\affil[13]{%
  \orgdiv{Department of Systems Biology for Medicine and Frontier Innovation Center},
  \orgname{School of Basic Medical Sciences, Fudan University},
  \orgaddress{\city{Shanghai}, \postcode{200032}, \country{China}}}

\affil[14]{%
  \orgdiv{Department of General Surgery},
  \orgname{Zhongshan Hospital, Fudan University},
  \orgaddress{\city{Shanghai}, \postcode{200032}, \country{China}}}

\affil[15]{%
  \orgname{Shanghai Key Laboratory of Medical Image Computing and Computer Assisted Intervention},
  \orgaddress{\city{Shanghai}, \postcode{200032}, \country{China}}}

\affil[16]{%
  \orgdiv{Department of Applied Mathematics and Theoretical Physics},
  \orgname{University of Cambridge},
  \orgaddress{\city{Cambridge}, \country{UK}}}

\affil[17]{%
  \orgdiv{Victor Phillip Dahdaleh Heart \& Lung Research Institute, Department of Medicine},
  \orgname{University of Cambridge},
  \orgaddress{\city{Cambridge}, \country{UK}}}

\affil[18]{%
  \orgname{Centre for AI and Decision Sciences, Alliance Manchester Business School, The University of Manchester},
  \orgaddress{\city{Manchester}, \country{UK}}}

\affil[19]{%
  \orgname{Data Science Institute, Imperial College London},
  \orgaddress{\city{London}, \country{UK}}}

\abstract{Biological ageing varies across organs and among individuals of the same chronological age. Although chronological age guides colorectal cancer screening, the clinical significance of variation in intestinal ageing remains unclear. Here we show that colonoscopies reported as normal reveal a mucosal ageing phenotype associated with colorectal lesions detected years later. We developed GutAge, an artificial intelligence-based ageing clock, using images from 104{,}598 negative colonoscopies. Across ten evaluation cohorts, GutAge estimated chronological age with an overall mean absolute error of 4.97 years. Generative modelling linked an older mucosal appearance to less distinct vascular markings. Mouse histology and human mucosal transcriptomics provided complementary evidence of vascular changes associated with intestinal ageing. In an exploratory retrospective cohort, each standard deviation increase in the mucosal age gap was associated with a 14\% higher hazard of polyp detection and a 15\% higher hazard of adenoma or adenocarcinoma detection after adjustment for chronological age and sex. These findings identify a vascular correlate of intestinal ageing and raise the possibility that mucosal age could help guide the timing of repeat colorectal cancer screening.}


\maketitle

\section{Introduction}\label{intro}

Ageing is accompanied by a decline in the regenerative capacity of the intestinal epithelium\cite{gutagePentinmikko2019} and an increase in the incidence of colorectal cancer\cite{gutageUSPSTF2021}. Chronological age is a key determinant of when average-risk adults are recommended to begin colorectal cancer screening\cite{gutageUSPSTF2021}. Yet the extent of intestinal ageing may vary among individuals of the same chronological age. The implications of this variation for subsequent colorectal disease remain poorly understood. Previous studies have sought to characterise intestinal ageing by estimating the epigenetic age of the colonic mucosa from DNA methylation profiles\cite{gutageWang2020Methylation} and gut microbial age from faecal metagenomic profiles\cite{gutageWang2024Microbiome}. The need for additional sampling and specialised laboratory assays may limit the use of these approaches in routine clinical practice\cite{gutagePorcari2025}.

Colonoscopy is a widely used, guideline-recommended modality for colorectal cancer screening and the reference standard for detecting colorectal neoplasia\cite{gutageUSPSTF2021,gutageRex2024}. It enables direct visualisation of the colorectal mucosa and the biopsy or removal of lesions during a single examination\cite{gutageZauber2012}. Advances in artificial intelligence (AI) have further facilitated real-time polyp detection\cite{gutageWang2019Detection} and optical characterisation of polyp histology\cite{gutageMori2018}. However, both conventional and AI-assisted assessment have largely focused on visible lesions. Even examinations reported as normal yield a detailed visual record of the mucosa across the colon and rectum, capturing interindividual differences that are rarely quantified in clinical practice. These routinely acquired images offer an opportunity to study intestinal ageing in vivo without additional sampling or procedural burden. Whether normal-appearing colorectal mucosa harbours a measurable phenotype of intestinal ageing remains unclear.

\begin{figure}[!htbp]
\centering
\includegraphics[width=\textwidth,height=0.73\textheight,keepaspectratio]{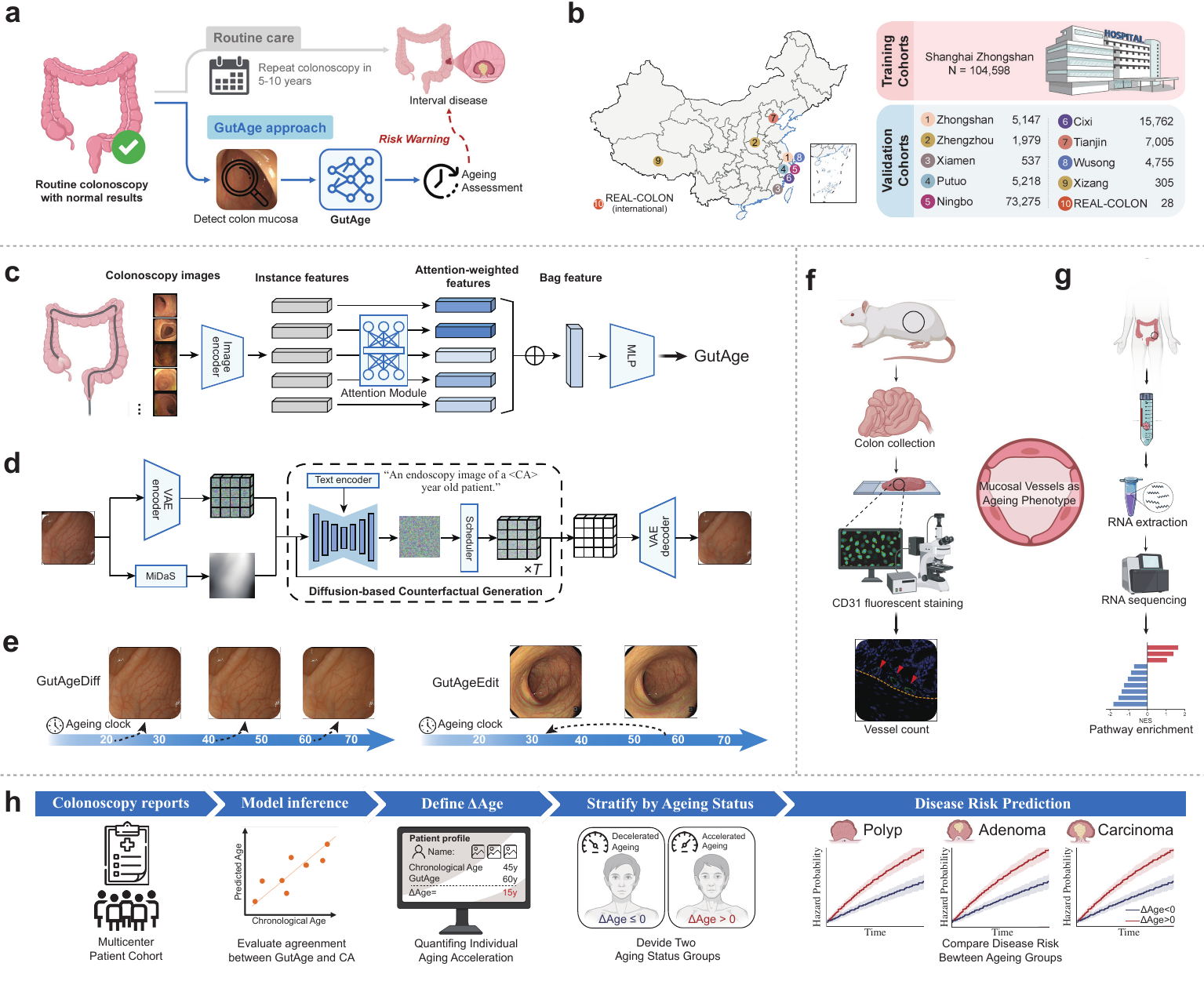}
\caption{\textbf{Development, interpretation and clinical evaluation of GutAge.}
\textbf{a}, Conceptual framework for assessing intestinal ageing from routine colonoscopy images and investigating its potential for risk stratification following a negative examination.
\textbf{b}, Geographical distribution and cohort sizes across nine hospitals in China and the international REAL-COLON cohort. GutAge was developed using 104{,}598 negative colonoscopies from Zhongshan Hospital and evaluated across ten cohorts. Numbers denote colonoscopy examinations. The internal holdout cohort comprised 3{,}269 negative examinations and 1{,}878 examinations with colorectal abnormalities.
\textbf{c}, Attention-based multiple-instance learning architecture of GutAge. Features extracted from individual images are aggregated using learned attention weights to generate a single age estimate per examination. MLP, multilayer perceptron.
\textbf{d}, Age- and depth-conditioned diffusion framework for generating and editing colonoscopy images. A target age and a relative depth map derived using MiDaS guide the denoising process while constraining the underlying mucosal geometry. VAE, variational autoencoder. $T$, number of denoising steps.
\textbf{e}, Age-conditioned image generation (GutAgeDiff, left) and individualised counterfactual age editing (GutAgeEdit, right), illustrating age-related differences in the visibility of mucosal vessels.
\textbf{f}, CD31 immunofluorescence and quantification of colonic vessel density in mice.
\textbf{g}, RNA sequencing and gene set enrichment analysis of human mucosal biopsies from four colorectal regions to investigate the transcriptional correlates of mucosal ageing. NES, normalised enrichment score.
\textbf{h}, Longitudinal evaluation of mucosal age acceleration. Gut-delta-age ($\Delta\mathrm{Age}$) was calculated as the deviation of GutAge from its expected value at a given chronological age in a negative-colonoscopy reference population. Associations with subsequent colorectal lesion detection were assessed using Kaplan--Meier analysis and Cox proportional hazards models with a 3-year landmark. Curves are schematic. CA, chronological age.}
\label{fig:overview}
\end{figure}

Here we developed GutAge, an AI-based clock that quantifies this phenotype from routine colonoscopy images (Fig.~\ref{fig:overview}). Drawing on a source population of 219{,}588 patients, we trained GutAge to estimate chronological age from 104{,}598 negative colonoscopies and evaluated its generalisability across independent cohorts from multiple centres. To interpret GutAge, we developed a diffusion-based generative framework for structure-preserving age editing of colonoscopy images. Generative and perturbation analyses implicated mucosal vascular patterns as a potential imaging correlate of intestinal ageing. We further explored the biological basis of this observation using mouse colonic histology and human mucosal transcriptomics. Finally, we asked whether intestinal age estimated from a negative colonoscopy was associated with the subsequent detection of colorectal lesions independently of chronological age.

\section{Results}\label{sec:results}

\subsection{Study overview}\label{sec:overview}

We analysed 218{,}609 colonoscopies from nine centres in China and the international REAL-COLON cohort for model development and validation (Fig.~\ref{fig:overview}b). Colonoscopies with no reported colorectal abnormalities were classified as negative (see Methods). We trained GutAge to estimate chronological age using 104{,}598 negative colonoscopies from Zhongshan Hospital, with a mean of 57.2 images per examination. GutAge uses attention-based multiple-instance learning to aggregate features across multiple mucosal views and generate a single age estimate per examination (Fig.~\ref{fig:overview}c). We evaluated its generalisability on 112{,}133 examinations across ten cohorts comprising a temporally held-out internal cohort and nine external cohorts.

To identify mucosal features associated with ageing, we combined image perturbation analyses with diffusion-based counterfactual image editing. By varying the target age while holding the depth map fixed, we visualised age-related differences in mucosal appearance while preserving the overall geometry of the lumen and mucosal folds (Fig.~\ref{fig:overview}d,e). We investigated the biological correlates of these features using quantitative vascular histology in mice and RNA sequencing of human mucosal biopsies (Fig.~\ref{fig:overview}f,g). For clinical analyses, we defined Gut-delta-age ($\Delta\mathrm{Age}$) as the deviation of GutAge from its expected value at a given chronological age. We compared $\Delta\mathrm{Age}$ across eight colorectal conditions using individuals with negative colonoscopies as the reference group. Longitudinal associations were evaluated using a 3-year landmark design and Cox proportional hazards models adjusted for age and sex (Fig.~\ref{fig:overview}h).

\subsection{Decoding age-related signals in normal-appearing colorectal mucosa}\label{sec_gutage}

\begin{figure}[!htbp]
    \centering
    \includegraphics[width=\linewidth]{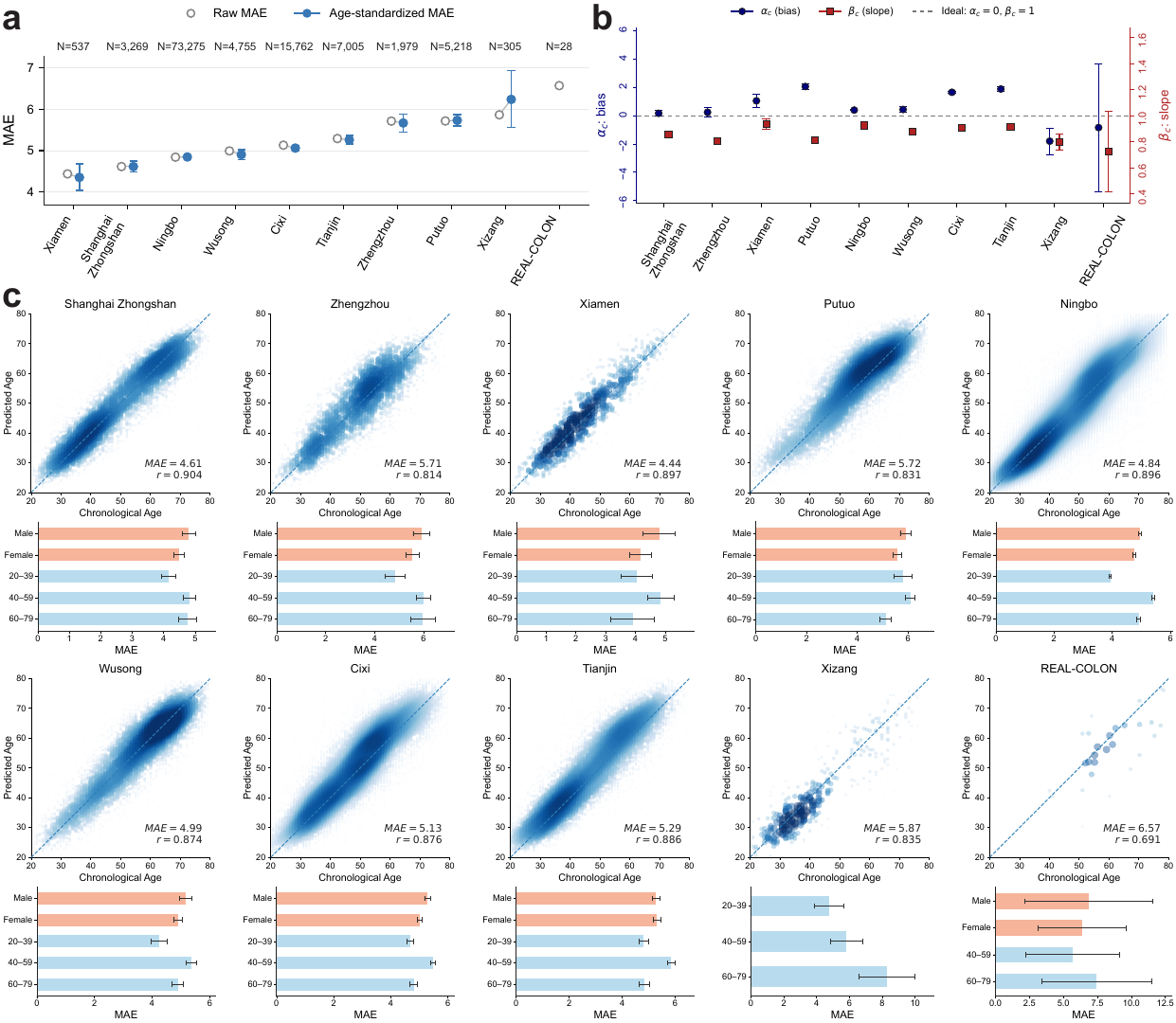}
    \caption{\textbf{Accuracy and calibration of GutAge across ten evaluation cohorts.}
    \textbf{a}, Mean absolute error (MAE) of chronological age estimation across cohorts. Open circles indicate raw MAEs and blue circles indicate MAEs standardised to the age distribution of the internal test cohort at Zhongshan Hospital. Numbers above each cohort denote the number of examinations evaluated. Age-standardised MAE was not calculated for REAL-COLON owing to the absence of participants aged 20--39 years.
    \textbf{b}, Cohort-specific calibration of GutAge. Blue circles indicate the estimated bias at 50 years of age ($\alpha_c$, left axis), and red squares indicate the slope of the regression of GutAge on chronological age ($\beta_c$, right axis). The dashed line indicates ideal calibration ($\alpha_c=0$ and $\beta_c=1$).
    \textbf{c}, Relationship between GutAge and chronological age in each cohort. Each point represents an individual colonoscopy. Dashed lines indicate equality between estimated and chronological age. Inset values report the MAE and Pearson's correlation coefficient ($r$). Bar plots below each scatter plot show MAEs stratified by sex (orange) and age group (blue), where available.
    Error bars in \textbf{a--c} indicate 95\% confidence intervals.}
    \label{fig:GutAge_xy}
\end{figure}

Developed using negative colonoscopies from a single centre, GutAge captured age-related variation in normal-appearing colorectal mucosa across all ten evaluation cohorts, with an overall mean absolute error (MAE) of 4.97 years (Fig.~\ref{fig:GutAge_xy}a,c). In the internal test cohort of 3{,}269 participants, the MAE was 4.61 years and the Pearson correlation coefficient ($r$) was 0.904. Across eight external centres in China, MAEs ranged from 4.44 to 5.87 years, with correlations of 0.814--0.897. Standardisation to the age distribution of the internal test cohort had little effect on MAE at most centres (Fig.~\ref{fig:GutAge_xy}a). In the international REAL-COLON cohort, comprising 28 examinations, the MAE was 6.57 years ($r=0.691$).

Estimation errors were broadly similar between male and female participants but varied across age groups (Fig.~\ref{fig:GutAge_xy}c and Supplementary Fig.~\textcolor{blue}{S2}). We next examined how the number of images available per examination influenced estimation accuracy. In the internal test cohort, the MAE was 8.58 years when five images were sampled per examination, compared with 4.61 years when all eligible images were used. Increasing the number of sampled images progressively improved accuracy, with diminishing gains beyond approximately 60 images (Supplementary Fig.~\textcolor{blue}{S1}).

Calibration analyses revealed a consistent age-dependent bias across cohorts. Estimated calibration slopes were below unity in all ten cohorts, with GutAge tending to overestimate age in younger participants and underestimate it in older participants (Fig.~\ref{fig:GutAge_xy}b,c). To account for this bias, we calculated $\Delta\mathrm{Age}$ as the difference between each participant's GutAge and the expected value for their chronological age in a reference population with negative colonoscopies. Positive and negative values thus indicate an older and younger mucosal appearance, respectively, relative to individuals of the same chronological age.

\subsection{Generative modelling reveals age-related vascular patterns}\label{sec_genexp}

\begin{figure}[!htbp]
    \centering
    \includegraphics[width=\linewidth]{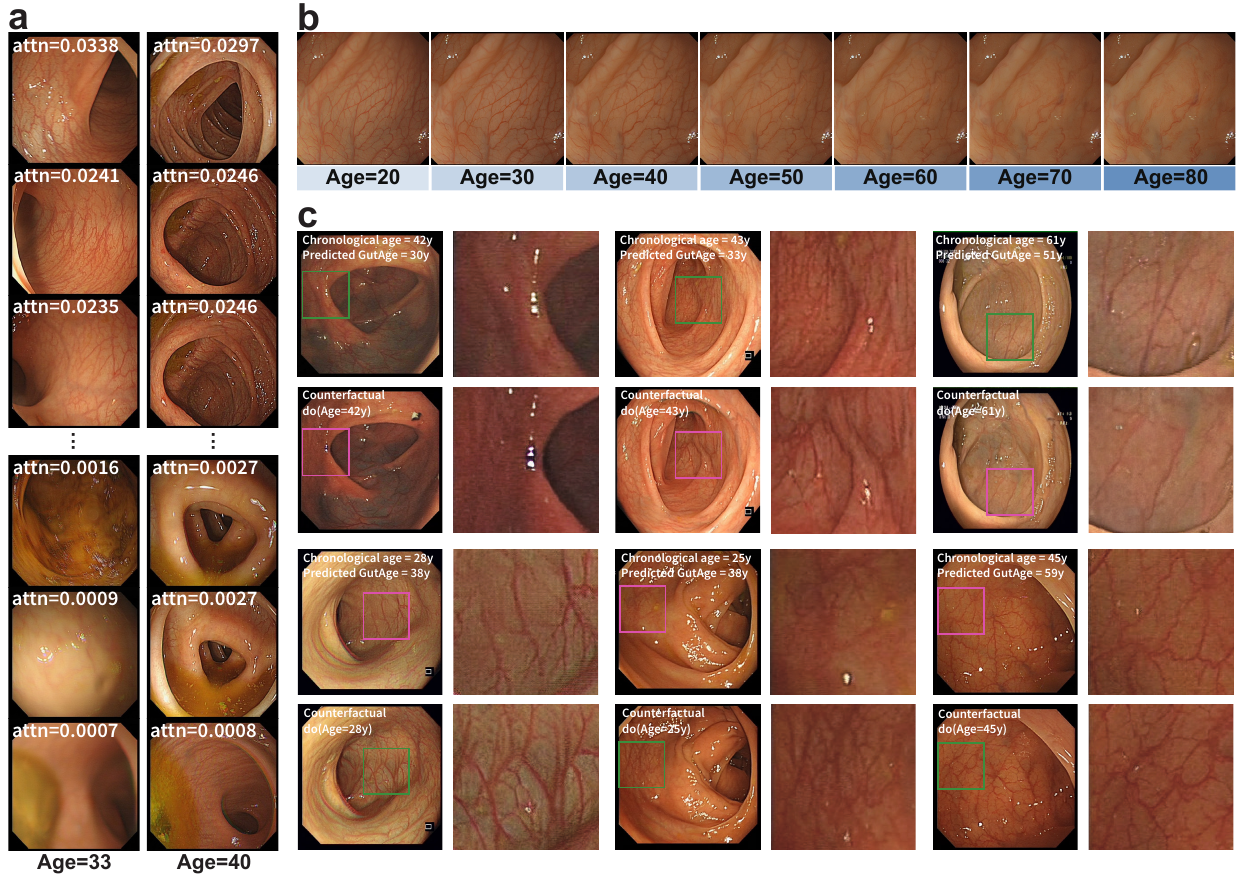}
    \caption{\textbf{Generative visualisation of age-related variation in mucosal vascular patterns.}
    \textbf{a}, Representative images from two randomly selected negative colonoscopies, one per column, ranked by the normalised attention weights assigned by GutAge. Images with the highest (top) and lowest (bottom) attention weights are shown. Overlaid values indicate the corresponding attention weights.
    \textbf{b}, Age-conditioned images generated by GutAgeDiff at target ages of 20--80 years in 10-year increments using a fixed relative depth map. Mucosal vascular markings become progressively less distinct with increasing target age, while the overall mucosal geometry is preserved.
    \textbf{c}, Individualised counterfactual age editing using GutAgeEdit in six participants. Each original image (rows 1 and 3) is shown above its edited counterpart (rows 2 and 4), generated by setting the target age to the participant's chronological age while retaining the original depth map. In the upper three examples, GutAge was lower than chronological age and vascular markings became less prominent after editing. The opposite pattern was observed in the lower three examples. Green and pink boxes indicate the younger and older age conditions, respectively. Magnified views of the boxed regions are shown to the right of each image.}
    \label{fig:gen}
\end{figure}

To investigate the visual features underlying age estimation, we first examined the attention weights assigned by GutAge to individual images within each colonoscopy. In representative examinations, images with high attention weights showed well-exposed mucosal surfaces with discernible vascular networks, whereas those with low weights were often blurred, poorly illuminated or obscured by residual bowel contents (Fig.~\ref{fig:gen}a). In the internal test cohort, greyscale conversion and patch shuffling increased the MAE from 4.61 years to 6.88 and 7.40 years, respectively. Blurring had the largest effect, increasing the MAE to 12.64 years (Supplementary Fig.~\textcolor{blue}{S3}). These findings indicated that age estimation was particularly sensitive to the loss of fine spatial detail.

To determine which aspects of mucosal appearance varied with age, we developed a diffusion model conditioned on chronological age and relative depth, using the highest-weighted image from each of 69{,}206 negative colonoscopies in the development cohort. Image quality and structural fidelity were assessed using complementary generative and reconstruction metrics (Supplementary Table~\textcolor{blue}{S6}). In its generative mode (GutAgeDiff), the model produced images at target ages ranging from 20 to 80 years in 10-year increments, with the depth map held fixed to constrain the overall geometry of the lumen and mucosal folds (Fig.~\ref{fig:gen}b). With increasing target age, mucosal vascular markings became progressively less prominent, and fewer fine vascular branches were discernible. This pattern emerged without explicit supervision of vascular morphology.

We next applied the same model to individual colonoscopy images through counterfactual age editing (GutAgeEdit). For each image, we retained the original depth map and set the target age to the participant's chronological age. An interactive web interface for GutAge estimation and counterfactual age editing is available at \url{http://gut-age.miccai.cloud/}. In the six illustrated cases (Fig.~\ref{fig:gen}c), mucosal vascular markings became less prominent when the target age exceeded the GutAge estimate and more prominent when it was lower. These bidirectional changes mirrored the pattern observed in the generated image series. Together, these findings point to reduced visibility of mucosal vessels as a potential imaging correlate of intestinal ageing.

\subsection{Histological and transcriptomic evidence for vascular changes associated with intestinal ageing}\label{sec_wetlab}

\begin{figure}[!htbp]
    \centering
    \includegraphics[width=\linewidth,height=0.73\textheight,keepaspectratio]{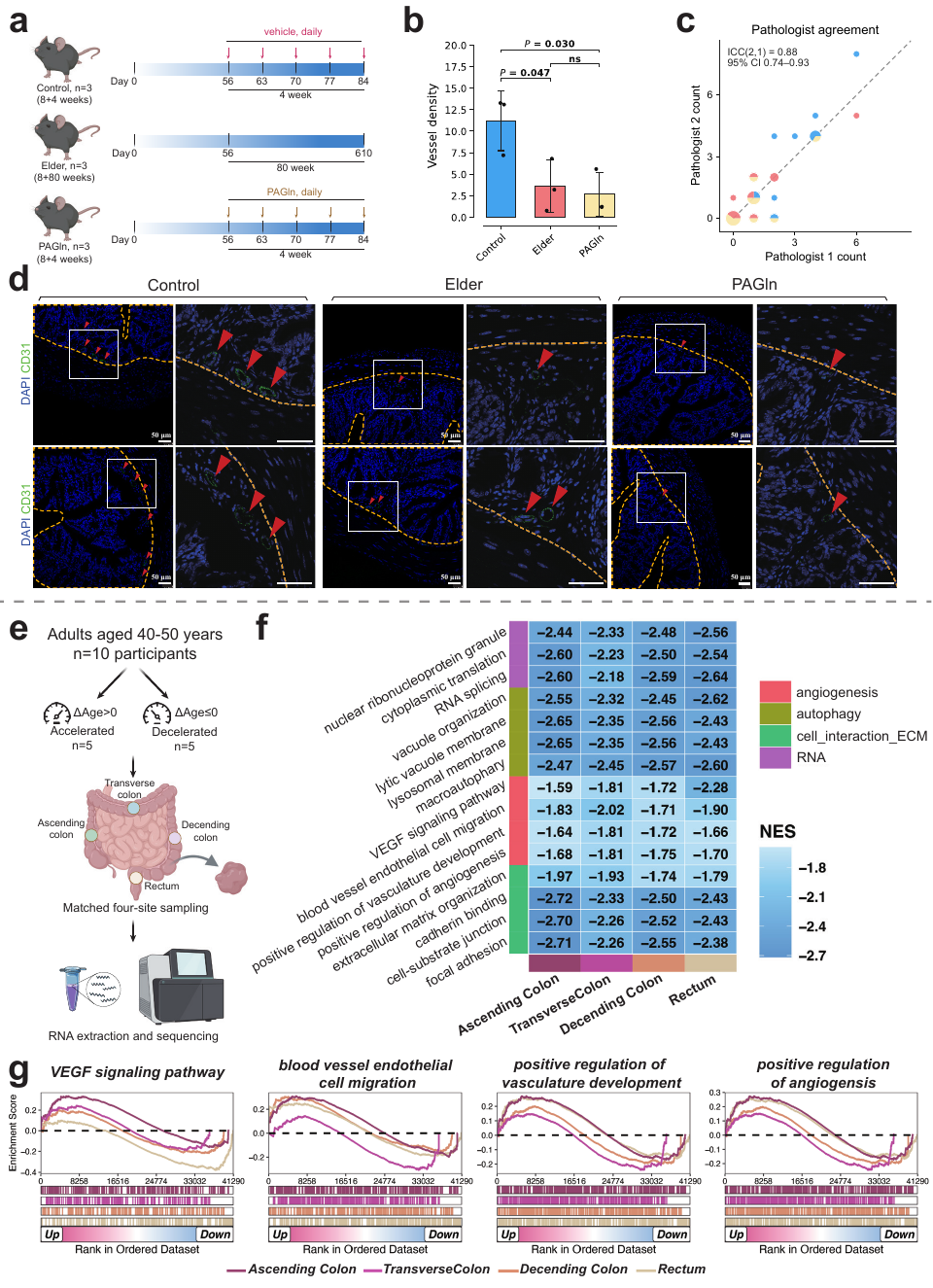}
    \caption{\textbf{Vascular correlates of intestinal ageing in mice and humans.} \textbf{a,} Eight-week-old mice received vehicle or PAGln daily for 4 weeks; Elder mice were followed until 20 months. \textbf{b,} Area-normalised CD31-positive vessel density in the mucosa and submucosa. Points show mouse means from three fields; bars, mean $\pm$ s.d.; \(n=3\) mice per group. \textbf{c,} Counts in 27 fields by two pathologists. Coordinates denote count pairs; circle area denotes the number of fields; sectors indicate group composition. \textbf{d,} Representative fields from control, Elder and PAGln-treated mice. DAPI, blue; CD31, green. Orange dashed lines mark the analysed mucosal and submucosal region, red arrowheads indicate vessels and boxes are magnified at right. Scale bars, 50 \(\mu\)m (overview). \textbf{e,} RNA-seq workflow for adults aged 40–50 years with four-region biopsies. \textbf{f,} Heatmap of normalized enrichment scores (NESs) for selected GO gene sets and KEGG pathways from GSEA comparing accelerated- and decelerated-ageing groups across four colorectal sites. Negative NESs denote enrichment among genes downregulated in accelerated ageing; row colours indicate functional classes. All shown gene sets reached FDR-adjusted \(P<0.05\). \textbf{g,} Enrichment plots for four angiogenesis-related gene sets. Curves show running scores; ticks, gene-set positions in the ranked transcriptome; colours, colorectal regions. PAGln, phenylacetylglutamine; ICC, intraclass correlation coefficient; GSEA, gene set enrichment analysis.}
\label{fig:wetlab}
\end{figure}

The reduced visibility of mucosal vascular markings in images generated at older target ages prompted us to examine whether intestinal ageing was accompanied by changes in vascular density at the tissue level. We quantified CD31-positive vessels in the colonic mucosa and submucosa of young control mice, naturally aged mice and young mice treated with phenylacetylglutamine (PAGln), a microbiota-associated metabolite reported to increase with age in humans and mice\cite{yang2025gut} (Fig.~\ref{fig:wetlab}a,b,d). Area-normalised vessel density (mean $\pm$ s.d., $n=3$ mice per group) was lower in both 20-month-old mice ($3.59\pm3.04$, $P=0.0469$) and PAGln-treated mice ($2.66\pm2.54$, $P=0.0301$) than in young controls ($11.18\pm3.46$). Vessel counts showed strong agreement between the two pathologists, with an intraclass correlation coefficient of 0.877 (95\% confidence interval, 0.74--0.93, Fig.~\ref{fig:wetlab}c and Supplementary Table~\textcolor{blue}{S7}).

We next asked whether vascular gene expression in normal-appearing colorectal mucosa varied with $\Delta\mathrm{Age}$ among individuals of similar chronological age. We prospectively enrolled ten consecutive adults aged 40--50 years with negative colonoscopies, five with $\Delta\mathrm{Age}>0$ and five with $\Delta\mathrm{Age}\leq0$ (Fig.~\ref{fig:wetlab}e and Supplementary Table~\textcolor{blue}{S13}). RNA sequencing of matched mucosal biopsies from the ascending colon, transverse colon, descending colon and rectum yielded 40 region-specific transcriptomes. Gene set enrichment analysis revealed a consistent vascular transcriptional signature across all four anatomical sites. Gene sets related to vascular endothelial growth factor (VEGF) signalling, endothelial cell migration, positive regulation of vasculature development and positive regulation of angiogenesis were negatively enriched at every site in participants with positive $\Delta\mathrm{Age}$ relative to those with non-positive $\Delta\mathrm{Age}$ (Fig.~\ref{fig:wetlab}f,g and Supplementary Fig.~\textcolor{blue}{S4}). Normalised enrichment scores (NESs) ranged from $-2.28$ to $-1.59$, with all 16 pathway--region comparisons reaching significance after false discovery rate correction ($P_{\mathrm{FDR}}<0.05$).

Beyond angiogenesis, negative enrichment was also observed for gene sets involved in autophagy and lysosomal function (NES, $-2.65$ to $-2.32$), cell--matrix interactions and adhesion (NES, $-2.72$ to $-1.74$), and RNA processing and translation (NES, $-2.64$ to $-2.18$) (Fig.~\ref{fig:wetlab}f). Together, these findings support a vascular component of intestinal ageing and link an older-than-expected mucosal appearance to broader transcriptional differences in cellular maintenance and tissue organisation.

\subsection{Gut age and colorectal risk after negative screening}\label{sec_clinical}

\begin{figure}[!htbp]
    \centering
    \includegraphics[width=\linewidth]{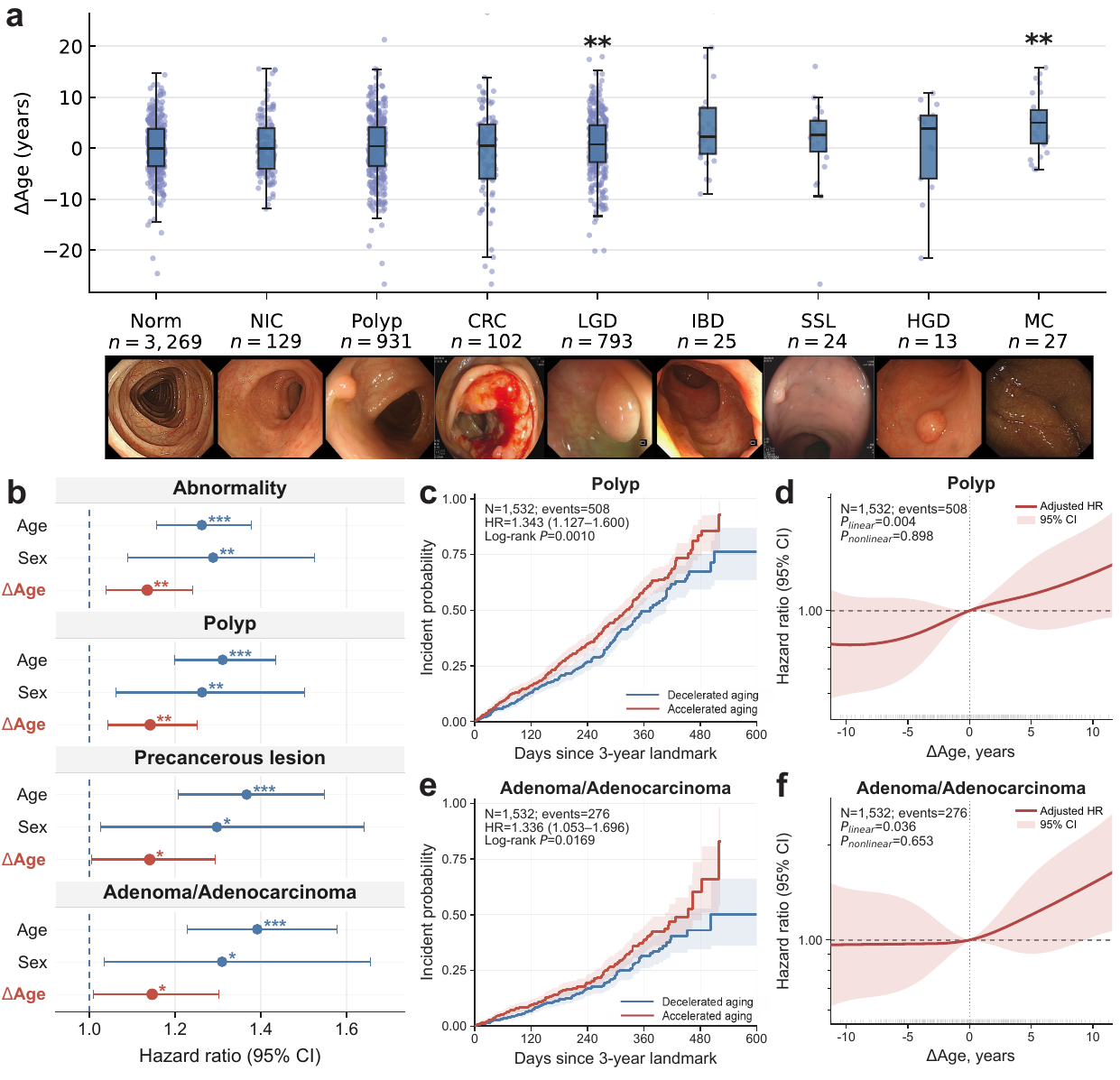}
    \caption{\textbf{Mucosal age acceleration and subsequent colorectal lesion detection after a negative colonoscopy.} \textbf{a,} $\Delta\mathrm{Age}$ in participants with normal colonoscopy or eight intestinal findings; representative images are shown below. Overlaid points represent a random sample of up to 350 observations per category for visualization. Boxes show the median and IQR; whiskers, 1.5 times the IQR; points, participants. \textbf{b,} Multivariable Cox models including chronological age, sex and $\Delta$age. Points and lines show HR and 95\% CI. \textbf{c,e,} Cumulative detection, calculated as one minus the Kaplan-Meier estimate, for polyp and adenoma or adenocarcinoma after the 3-year landmark, stratified as accelerated or decelerated ageing. Shading, pointwise 95\% CIs; \(P\) values, two-sided log-rank tests. Displayed HRs are from univariable Cox models. \textbf{d,f,} Age- and sex-adjusted restricted cubic-spline Cox models for continuous $\Delta$age. Curves show HRs relative to \(\Delta\mathrm{Age}=0\), with shaded pointwise CIs. Horizontal lines denote an HR of 1, and rug marks indicate the distribution of observed \(\Delta\mathrm{Age}\). \(P_{\mathrm{linear}}\) is from a two-sided Wald test and \(P_{\mathrm{nonlinear}}\) from a likelihood-ratio test comparing spline and linear models. NIC, non-inflammatory bowel disease colitis; CRC, colorectal cancer; LGD and HGD, low- and high-grade dysplasia; IBD, inflammatory bowel disease; SSL, sessile serrated lesion; MC, melanosis coli.}
\label{fig:clinical}
\end{figure}

We first examined the association between mucosal age acceleration, quantified by $\Delta\mathrm{Age}$, and eight prevalent colorectal conditions. After exclusion of images flagged as containing lesions, median $\Delta\mathrm{Age}$ was higher in seven of the eight diagnostic groups than in the negative-colonoscopy reference group (Fig.~\ref{fig:clinical}a). Differences remained statistically significant for low-grade dysplasia and melanosis coli after correction for multiple comparisons. The largest difference was observed for melanosis coli (median difference, 5.03 years, $P_{\mathrm{FDR}}=1.46\times10^{-3}$).

As existing disease may itself alter mucosal appearance, we next asked whether $\Delta\mathrm{Age}$ measured at a negative baseline colonoscopy was associated with lesions detected several years later. To approximate the clinical setting of repeat screening, we retrospectively assembled a cohort of individuals whose first repeat colonoscopy occurred at least 3 years after baseline. The longitudinal analyses were exploratory, with age eligibility criteria selected post hoc (see Methods). The 3-year landmark analyses included 1{,}532 participants for each outcome except precancerous lesions ($n=1{,}530$). Median follow-up beyond the landmark was 163.5 days (interquartile range, 73--276 days) for the analysis of any intestinal abnormality (Supplementary Table~\textcolor{blue}{S11}).

After adjustment for chronological age and sex, each standard deviation increase in baseline $\Delta\mathrm{Age}$ was associated with an approximately 14\% higher hazard of lesion detection across all four outcomes (Fig.~\ref{fig:clinical}b). The adjusted hazard ratio (HR) was 1.142 (95\% confidence interval (CI), 1.042--1.251) for colorectal polyps and 1.146 (1.009--1.302) for adenoma or adenocarcinoma. Similar associations were observed for any intestinal abnormality (HR, 1.135, 95\% CI, 1.039--1.240) and precancerous lesions (HR, 1.140, 95\% CI, 1.005--1.294) (Supplementary Table~\textcolor{blue}{S12}a).

Consistent with the continuous analyses, participants with accelerated mucosal ageing ($\Delta\mathrm{Age}>0$) showed higher cumulative probabilities of lesion detection across all four outcomes than those with $\Delta\mathrm{Age}\leq0$ (log-rank $P=0.0010$--$0.0189$, Fig.~\ref{fig:clinical}c,e and Supplementary Fig.~\textcolor{blue}{S5}). The corresponding unadjusted HRs were 1.343 (95\% CI, 1.127--1.600) for polyps and 1.336 (1.053--1.696) for adenoma or adenocarcinoma. Age- and sex-adjusted restricted cubic-spline analyses showed no evidence of nonlinearity for either outcome ($P_{\mathrm{nonlinear}}=0.898$ and 0.653, respectively, Fig.~\ref{fig:clinical}d,f and Supplementary Fig.~\textcolor{blue}{S6}). Together, these findings suggest that mucosal age acceleration detectable at an otherwise negative colonoscopy is associated with subsequent colorectal lesion detection independently of chronological age.

\section{Discussion}\label{sec:discussion}

Routine colonoscopy images reveal quantifiable variation in intestinal ageing even in the absence of visible lesions. Across ten cohorts, GutAge captured age-related differences in the appearance of normal colorectal mucosa. Generative modelling identified reduced visibility of fine mucosal vessels as a feature of older-appearing mucosa, with complementary evidence of vascular changes from mouse histology and human mucosal transcriptomics. Among individuals with a negative baseline colonoscopy, an older-than-expected mucosal appearance was associated with subsequent detection of colorectal lesions after adjustment for chronological age and sex.

Ageing clocks derived from brain and retinal images have linked deviations between estimated and chronological age to dementia\cite{lee2022deep} and cardiometabolic traits\cite{trofimova2026deep}, respectively. Similarly, a plasma proteomic clock trained to estimate chronological age identified differences in subsequent disease incidence and mortality among individuals of the same age\cite{argentieri2024proteomic}. Organ-specific proteomic clocks have further revealed heterogeneity in biological ageing across organs within individuals and linked organ-specific age gaps to disease susceptibility and longevity\cite{oh2023organ,oh2025plasma}. GutAge extends this framework to the intestine, taking advantage of the direct visualisation of the colorectal mucosa afforded by routine colonoscopy to integrate multiple views of an intact organ in vivo. Although chronological age was the sole training target, $\Delta\mathrm{Age}$ was associated with both mucosal gene expression and subsequent colorectal findings. These associations with independently assessed biological and clinical features suggest that variation in GutAge among individuals of the same chronological age captures biologically relevant differences in mucosal state.

An important contribution of the generative analysis was its ability to translate an age-related imaging signal into a testable biological hypothesis. Attention weights indicated which mucosal views GutAge prioritised, and image perturbation analyses revealed the sensitivity of age estimation to fine spatial detail. However, spatial localisation alone offers limited insight into the anatomical features underlying a prediction\cite{saporta2022benchmarking}. Generative models provide a complementary approach by allowing alternative appearances of the same anatomical region to be compared directly\cite{degrave2025auditing}. Using a separate diffusion model trained on images prioritised by GutAge, we varied the target age while constraining the geometry of the lumen and mucosal folds through a fixed depth map. Fine vascular branches became progressively less distinct with increasing target age, despite the absence of vascular annotations during training. Counterfactual editing of individual images yielded corresponding changes in vascular visibility in both directions. Although these visualisations cannot establish the contribution of vascular features to individual GutAge estimates, they led us to hypothesise that age-related differences in mucosal appearance may reflect changes in vascular density and angiogenic activity.

The intestinal microvasculature provides a potential link between the observed imaging phenotype and epithelial renewal. A proteomic atlas of human tissues spanning five decades identified the vasculature among the tissues exhibiting relatively early and pronounced age-related changes\cite{ding2025comprehensive}. In the ageing mouse intestine, microvessels lose pericyte coverage and become more permeable\cite{jeong2017microvasculature}. We observed lower colonic vessel density in both naturally aged mice and young mice treated with PAGln than in young controls. In humans, an older-than-expected mucosal appearance was associated with negative enrichment of gene sets involved in angiogenesis, VEGF signalling and endothelial cell migration. This transcriptional signature was consistent across all four anatomical sites examined, from the ascending colon to the rectum. The finding for endothelial cell migration is particularly relevant to intestinal homeostasis. In the mouse small intestine, apelin-dependent migration of endothelial cells maintains perfusion of the crypt niche and supports epithelial progenitor cell function\cite{bernier2022apelin}.

The concurrent negative enrichment of gene sets involved in cell--matrix interactions suggests a further connection between vascular changes and mucosal homeostasis. Extracellular matrix remodelling regulates epithelial regeneration following colonic injury\cite{Yui2018}, and age-related matrix stiffening has been proposed to compromise microvascular perfusion and contribute to tissue ageing\cite{ferrucci2026senescence}. The vascular and matrix-related transcriptional signatures observed here may therefore reflect interconnected changes in the tissue environment that sustains epithelial renewal. Differences in gene sets related to autophagy, lysosomal function and RNA processing also place this phenotype in the broader context of tissue ageing. Impaired autophagy is a recognised hallmark of ageing\cite{lopez2023hallmarks}, and the abundance of RNA splicing complexes declines with age across multiple human tissues\cite{ding2025comprehensive}. Together, these observations raise the possibility that subtle vascular features visible at colonoscopy reflect broader changes in mucosal maintenance and repair. How closely vascular visibility at endoscopy corresponds to local vessel density and angiogenesis-related gene expression remains to be established.

The persistently low incidence of colorectal cancer after a negative colonoscopy has prompted consideration of longer screening intervals in selected populations\cite{liang2024longer}. Yet some colorectal cancers are diagnosed before the next recommended examination\cite{rutter2018world}. The risk of interval colorectal cancer varies with the endoscopist's adenoma detection rate\cite{kaminski2010quality}, and long-term colorectal cancer risk after negative screening varies with demographic and lifestyle factors\cite{knudsen2025colorectal}. A complementary question is whether the biological state of the mucosa at the initial examination can help distinguish risk among individuals of the same age who receive the same negative result. Mucosal vascular patterns already inform the endoscopic characterisation of colorectal polyps\cite{hewett2012nice} and the assessment of inflammatory activity in ulcerative colitis\cite{travis2012uceis}. Established disease may therefore influence age estimates through changes in mucosal appearance, as illustrated by the pronounced elevation in $\Delta\mathrm{Age}$ in melanosis coli, which may partly reflect diffuse pigmentation. Of particular relevance to screening was the association observed among individuals with a negative baseline colonoscopy. In this exploratory longitudinal cohort, each standard deviation increase in baseline $\Delta\mathrm{Age}$ was associated with an approximately 14\% higher hazard of detection across all four outcomes after adjustment for chronological age and sex.

Several aspects of our findings merit further investigation. Although GutAge captured age-related variation across multiple centres in China, larger international cohorts would help establish its generalisability across diverse populations. Consistent performance across centres cannot fully exclude reliance on acquisition-related features shared across clinical settings\cite{degrave2021ai}. Inferring tissue state from clinical images and modelling its evolution over time are distinct but complementary tasks\cite{wang2026life}. Serial colonoscopies could determine whether the age-related differences in mucosal appearance suggested by generative modelling also occur within individuals as they age. Larger studies integrating endoscopic imaging with mucosal histology, transcriptomics, microbiome and metabolomic profiling could help elucidate the cellular and microbial determinants of this ageing phenotype. The exploratory longitudinal analysis was based on retrospective data from individuals who returned for colonoscopy at a single centre and remains susceptible to selection bias and residual confounding. Although the 3-year landmark established temporal separation between baseline assessment and subsequent lesion detection, the timing of lesion development remains uncertain.

Our findings suggest that routine colonoscopy can reveal biologically relevant variation in mucosal ageing even among individuals whose examinations are classified as normal. As GutAge can be derived from routinely acquired images without additional sampling or procedural burden, it offers an opportunity to investigate individual differences in colorectal risk following a negative examination. Chronological age is already central to decisions about when to begin colorectal cancer screening\cite{gutageUSPSTF2021}. Whether mucosal age can help determine when screening should be repeated is an important question for prospective studies.

\section{Methods}\label{method}

\subsection{Study populations}

\begin{figure}[htbp]
\centering
\includegraphics[width=\textwidth]{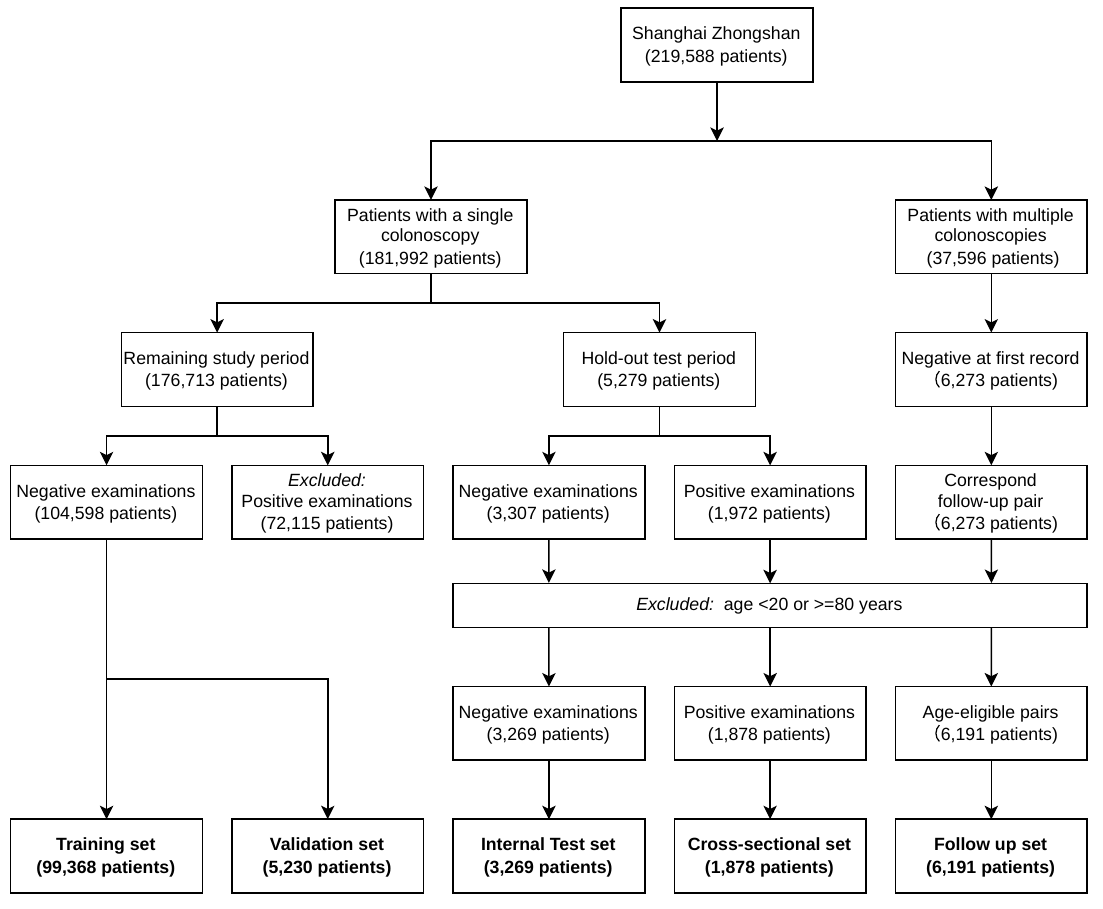}
\caption{
\textbf{Patient-level allocation of the Zhongshan Hospital cohorts.} Hierarchical allocation of the 219,588-patient source population into model-development, temporal hold-out and longitudinal cohorts. Patients with multiple recorded colonoscopies whose first examination was negative were allocated to the longitudinal cohort. Among patients with a single colonoscopy, examinations performed between 15 August and 29 September 2022 formed the temporal hold-out cohort; age restriction to 20--79 years yielded the internal test and cross-sectional cohorts. The remaining eligible negative examinations were divided at the patient level into the training and model-selection sets. Boxes report the number of unique patients at each stage.
\label{fig:eligibility}
}
\end{figure}

The source population at Zhongshan Hospital, Fudan University, comprised 219,588 patients. Cohorts were allocated hierarchically by patient identifier, maintaining separation among development, internal holdout and longitudinal cohorts (Fig.~\ref{fig:eligibility}). 6,273 patients had a negative first recorded examination and at least one subsequent examination. Restricting baseline age to 20--79 years yielded 6,191 participants for longitudinal cohorts. Among patients with a single recorded colonoscopy, those examined between 15 August and 29 September 2022 were held out to the internal test cohort, including 3,269 negative and 1,878 abnormal examinations from participants aged 20--79 years. Negative examinations provided the internal test set and cross-sectional reference population; abnormal examinations contributed to cross-sectional disease groups. Negative examinations satisfied the report dictionary in Supplementary Table~\textcolor{blue}{S1}. The development cohort comprised 104,598 eligible negative examinations with 5,984,182 quality-controlled images from 104,598 participants aged 13--96 years, recorded between January 2020 and June 2025.

Cross-sectional disease groups comprised non-IBD colitis, colorectal polyps, colorectal cancer, low-grade dysplasia, high-grade dysplasia, inflammatory bowel disease, sessile serrated lesions and melanosis coli. When available, pathology findings took precedence over colonoscopy report conclusions. Among colorectal cancer, high-grade dysplasia and low-grade dysplasia, only the most advanced diagnosis was retained; other group memberships were non-exclusive. Before GutAge inference, lesion frames were excluded for an EndoKED\cite{wangEndoKED} score above 0.5 or a PraNet\cite{fan2020pranet} lesion mask occupying more than 5\% of the image area. Remaining frames underwent standard quality control, and examinations required at least one eligible frame. Group characteristics and exclusion counts are provided in Supplementary Tables~\textcolor{blue}{S9} and \textcolor{blue}{S10}.

In longitudinal cohort, the baseline examination was used to estimate GutAge and $\Delta\mathrm{Age}$. For patients with a subsequent positive colonoscopy, the most recent positive examination was retained as the follow-up examination; for those without one, the most distant negative colonoscopy was retained. A 3-year landmark analysis was applied separately to four endpoint-specific risk sets: any intestinal abnormality, colorectal polyps, precancerous lesions and adenoma or adenocarcinoma. The resulting risk sets comprised 1,530 to 1,532 participants. Detailed exclusion flows, landmark-period events, follow-up distributions, person-time, endpoint counts and delta-age group sizes are reported in Supplementary Table~\textcolor{blue}{S11}.

External evaluation included 108,836 negative examinations and 4,491,188 images from eight Chinese hospitals, restricted to ages 20--79 years. Examination dates ranged from 1 January 2020 to 1 August 2025. The eight participating hospitals were (i) Zhengzhou Central Hospital Affiliated To Zhengzhou University, (ii) Zhongshan Hospital, Fudan University (Xiamen), (iii) Zhejiang Putuo Hospital, (iv) The First Affiliated Hospital of Ningbo University, (v) Affiliated Cixi Hospital, Wenzhou Medical University, (vi) Tianjin First Central Hospital, (vii) Wusong Branch of Zhongshan Hospital, Fudan University, and (viii) Shigatse People's Hospital. We also evaluated REAL-COLON, comprising 60 complete colonoscopy videos from the United States, Italy, Austria and Japan\cite{realcolon}. Eligibility required age 20--79 years and a Boston Bowel Preparation Scale score of 9. After uniformly sampling 200 frames per video, manual screening and automated quality control retained 28 examinations and 3,776 images. Together with internal testing, these datasets provided 112,133 evaluation examinations. Cohort dates, image counts, age distributions and available sex counts are reported in Supplementary Table~\textcolor{blue}{S4}.

\subsection{Image acquisition and preprocessing}

Endoscopists captured key frames during routine colonoscopy. NBI and other special-mode images were subsequently excluded during quality control, whose detail is provided in Supplementary Table~\textcolor{blue}{S4}a.

Peripheral borders and overlaid information were removed using image-based cropping. A ResNet-18 binary classifier trained on more than 1,000 manually screened images excluded extracorporeal views, motion blur, close-contact views, faecal or fluid obscuration, and special imaging modes\cite{ali2021deep}. Images were retained at an eligible-class probability of at least 0.5.

Quality-classifier inputs were resized to $256\times256$ pixels, centre-cropped to $224\times224$ pixels and ImageNet-normalized. GutAge optimization used the same initial resize, random resized cropping to $224\times224$ pixels with area scale 0.8--1.0, and horizontal flipping with probability 0.5. Model selection and testing used centre cropping. RGB tensors were normalized with means $(0.485,0.456,0.406)$ and standard deviations $(0.229,0.224,0.225)$.

\subsection{Development of the GutAge model}

GutAge used attention-based multiple-instance learning\cite{abmil}, representing each examination as a bag of eligible frames (Fig.~\ref{fig:overview}c). Each image was encoded using an EfficientNetV2-S backbone and fine-tuned end to end \cite{efficientnetv2}. The backbone produced a 1,280-dimensional feature vector, which was passed through a projection head comprising two 1,024-unit linear layers. Each layer was followed by layer normalization and a rectified linear unit, with dropout at a probability of 0.5 applied before each linear transformation. This produced an image representation

\[
e_i=g_{\phi}\!\left(f_{\theta}(x_i)\right)\in\mathbb{R}^{1024}.
\]

A single-head additive attention module with a hidden dimension of 512 assigned an unnormalized score to each image:

\[
s_i=\mathbf{w}^{\top}\tanh\!\left(\mathbf{V}e_i+\mathbf{b}\right)+b_a,
\]

where \(\mathbf{V}\in\mathbb{R}^{512\times1024}\), \(\mathbf{b}\in\mathbb{R}^{512}\), \(\mathbf{w}\in\mathbb{R}^{512}\) and \(b_a\) were learnable parameters. The scores were normalized across all images in the examination and used to construct an examination-level representation:

\[
a_i=\frac{\exp(s_i)}{\sum_{j=1}^{k}\exp(s_j)},\qquad
z=\sum_{i=1}^{k}a_i e_i,
\]

where \(\sum_i a_i=1\) and \(z\in\mathbb{R}^{1024}\). A linear prediction head mapped \(z\) to 100 logits corresponding to integer ages from 1 to 100 years. (Supplementary Fig.~\textcolor{blue}{S7}) Chronological age was encoded as a discrete Gaussian target distribution with a SD of 3 years, truncated and renormalized over ages 1--100 years. Output logits were converted to age probabilities by softmax. All model components were optimized jointly by minimizing the Kullback--Leibler divergence between the target and predicted distributions. GutAge was calculated as the expectation of the predicted age distribution,
\[
\mathrm{GutAge}=\sum_{c=1}^{100}c\,p_c,
\]
where \(p_c\) denotes the predicted probability of age \(c\).

Development examinations were randomly divided at patient level in a 95:5 ratio using seed 42 into 99,368 training and 5,230 validation records. Examinations without at least one eligible frame were excluded. Both subsets used 32-frame bags resampled on each load, without replacement when sufficient frames were available and with replacement otherwise. AdamW training ran for 20 epochs with learning rate $10^{-4}$, weight decay $10^{-4}$. An epoch-wise cosine schedule decreased the learning rate to zero. Two NVIDIA A100-SXM4-80GB GPUs were used to train with a global batch size of 16. The checkpoint with the lowest model-selection MAE was retained. Python, NumPy and PyTorch used seed 42. Development used PyTorch 2.5.1+cu124 and torchvision 0.20.1+cu124 (Supplementary Table~\textcolor{blue}{S3}).

\subsection{Age- and structure-conditioned generative model}

We developed an age- and structure-conditioned latent diffusion model to visualize image features associated with GutAge. A random subset of 69,206 development examinations contributed the highest-attention frame per examination, its chronological-age label and a relative-depth map estimated using MiDaS v3.0\cite{midas}. Triplets were split 9:1 into 62,285 training and 6,921 model-selection records using seed 42. Matching crop boxes were applied to images and depth maps, followed by bilinear resizing of the shorter side to 512 pixels and $512\times512$ centre cropping. Image and depth tensors were scaled to $[-1,1]$ and $[0,1]$, respectively. The generator combined Stable Diffusion v1.5\cite{diffusion} with pretrained depth-conditioned ControlNet\cite{controlnet}. Chronological age entered the prompt \texttt{an endoscopy image of a \{chronological age\} year old patient}. The VAE and CLIP encoder were frozen; ControlNet and the U-Net middle, upsampling and output-convolution blocks were fine-tuned by minimizing mean squared noise-prediction error.

AdamW optimization ran for 20,000 steps with learning rates $10^{-4}$ for ControlNet and $5\times10^{-5}$ for trainable U-Net parameters. Settings were weight decay 0.01, with 500 warm-up steps followed by constant learning rates. One A100-SXM4-80GB GPU was used to train: four images per batch and four accumulation steps gave an effective batch size of 16. The full model-selection set was evaluated every 500 steps and minimum mean loss selected step 17,000. (Supplementary Table~\textcolor{blue}{S5}).

GutAgeDiff generated $512\times512$ images from depth maps using UniPC\cite{zhao2023unipc}, 100 steps, guidance 7.5 and ControlNet scale 1.0. GutAgeEdit instead initialized from the source image, using its depth map and chronological age as conditions. Editing used 100-step DDIM sampling, strength 0.35, guidance 7.5, ControlNet scale 1.0 and seed 42. Source images and depth maps were bicubically resized to $512\times512$ pixels. The editing negative prompt was \texttt{low quality, blurry, distorted, artifact, unrealistic, overexposed, underexposed, bad anatomy}.

Generative evaluation paired outputs conditioned on test-image depth and chronological age with their source images (Supplementary Table~\textcolor{blue}{S6}). Fr\'echet inception distance (FID) and kernel inception distance (KID) used Clean-FID 0.1.35 in clean mode with Inception-v3 features. Feature extraction used channel-wise bicubic resizing to $299\times299$ pixels without integer quantization. KID averaged 100 cubic-kernel estimates from subsets of up to 1,000 images per set, sampled without replacement using seed 42. Inception score (IS) used torch-fidelity 0.4.0 with up to ten splits and was summarized by split mean and standard deviation. Paired peak signal-to-noise ratio (PSNR) and structural similarity index measure (SSIM) used scikit-image 0.26.0 after bicubic resizing to $512\times512$ RGB and scaling to $[0,1]$, with data range 1.0. SSIM used Gaussian weighting ($\sigma=1.5$), population covariance and RGB-channel averaging.

\subsection{Mouse experiments and CD31 immunohistochemistry}

Mouse colon specimens were fixed overnight at 4°C in 4\% paraformaldehyde dissolved in PBS. Following fixation, the tissues underwent dehydration and paraffin embedding. Sectioned paraffin blocks were processed via deparaffinization, rehydration, heat-induced antigen retrieval, and blocking. Thereafter, sections were incubated with diluted primary antibodies against CD31 (CST, Cat\# 77699S) at 4°C overnight. A Goat Anti-Rabbit IgG H\&L conjugated to Alexa Fluor${}^{\circledR}$ 488 (Abcam, ab150077) served as the secondary antibody, and DAPI was employed for nuclear counterstaining. Fluorescent and confocal micrographs were subsequently acquired.

Reader-averaged counts were divided by the fraction of whole-field area occupied by this compartment. Three field densities were averaged per mouse (Supplementary Table~\textcolor{blue}{S7}).

\subsection{Prospective human intestinal tissue collection}

Adults aged 40–50 years undergoing routine colonoscopy at the Endoscopy Center of Zhongshan Hospital, Fudan University, were enrolled. Eligible participants had endoscopically normal-appearing mucosa of the entire colon and rectum, with no visible tumor, active inflammation, ulceration, or bleeding, and provided written informed consent before the procedure. Exclusion criteria were coagulation disorders or thrombocytopenia, concurrent use of antiplatelet or anticoagulant drugs that could not be safely interrupted, inadequate bowel preparation, pregnancy or lactation, and detection of any lesion unsuitable for biopsy during colonoscopy. Before biopsy, coagulation status, medication history, and mucosal appearance were reassessed by the endoscopist to confirm sampling safety. Colonoscopy was performed under intravenous anesthesia, and all biopsies were obtained during routine colonoscopy, without additional endoscopic procedures or burden to participants. A total of ten participants were included in the present study. The study was approved by the Ethics Committee of Fudan University.
The feasibility and safety of obtaining mucosal biopsies from participants undergoing routine screening or diagnostic colonoscopy are well established\cite{biopsy1}, and rectal mucosal biopsies have previously been used in molecular studies of aging\cite{biopsy2,biopsy3}. Our biopsy design follows these precedents and was intended to obtain normal mucosal tissue from multiple colorectal sites for downstream RNA sequencing (RNA-seq).

All biopsies were performed by certified endoscopists. After the colonoscope reached the cecum, one biopsy specimen was obtained from each of four predefined sites—ascending colon, transverse colon, descending colon, and rectum—during scope withdrawal, using biopsy forceps. Because the gene expression profiles of the proximal (right) and distal (left) normal colon differ substantially, standardized multi-segment sampling was used to control for regional variation and to support site-stratified age-related transcriptomic analyses\cite{biopsy4}. The rectum is clinically defined as the distal bowel segment within approximately 15 cm of the anal verge\cite{biopsy5}; rectal biopsies were taken approximately 10 cm from the anal verge, consistent with the sampling practice of previous rectal mucosal studies\cite{biopsy6,biopsy7}. All biopsy sites appeared endoscopically normal; each site was visually inspected after sampling, and endoscopic hemostasis was performed when necessary.

Intestinal mucosal mRNA is highly susceptible to degradation, and post-sampling handling directly affects RNA quality\cite{biopsy8}. Accordingly, each biopsy specimen was immediately placed in RNA stabilization solution and stored at -80°C until RNA extraction and library construction. Storing endoscopic biopsy specimens in RNA stabilization solution has been validated for large-scale mucosal tissue studies\cite{biopsy9}.

\subsection{RNA sequencing and bioinformatic analysis}

Total RNA was extracted using TRIzol Reagent. Polyadenylated mRNA was subsequently enriched from total RNA using Oligo(dT) magnetic beads with the NEBNext Ultra II RNA Library Prep Kit. The enriched mRNA was fragmented and used as the template for first-strand cDNA synthesis with random oligonucleotide primers. After completion of cDNA synthesis and library construction, the libraries were amplified by PCR. Libraries from individual samples were normalized, pooled in equal volumes, serially diluted, and quantified before sequencing. The pooled libraries were sequenced on an Illumina platform to generate 150-bp paired-end reads.

Raw FASTQ files were subjected to quality control and preprocessing using Trimmomatic (v0.39), including adapter removal and filtering of low-quality reads. The resulting high-quality reads were quantified against the human GRCh38 reference using Salmon (v1.10.3), and the corresponding gene expression matrix was generated for downstream analyses. Differential expression analysis was performed using DESeq2 (v1.52.0), with gene-selection thresholds of unadjusted \(P<0.05\) and \(\log_2\) fold change \(>2\). Gene set enrichment analysis (GSEA) was performed using Gene Ontology (GO) gene sets and Kyoto Encyclopedia of Genes and Genomes (KEGG) pathways in clusterProfiler (v4.20.0). Analyses were conducted separately for each colorectal site using ranked gene lists derived from DESeq2 differential expression analysis. Genes were ranked by \(\log_2\) fold change without filtering by differential-expression thresholds, and gene sets with adjusted \(P<0.05\) were considered significantly enriched.

\subsection{Statistical analysis}

Analyses were performed using Python (version 3.12.5), SciPy (version 1.14.1), lifelines (version 0.30.0) and patsy (version 1.0.2). Unless otherwise stated, CIs are 95\% intervals, and statistical tests were two-sided unless otherwise specified. Reported $P$ values' adjustment procedures are described in the corresponding analysis sections.

\noindent\textbf{Age-estimation performance.} Age-estimation performance was evaluated among participants aged 20–79 years using the mean absolute error (MAE) and Pearson’s correlation coefficient $r$. To account for differences in age distributions across cohorts, age-standardized MAE was calculated as the weighted average of MAEs within three age groups (20–39, 40–59 and 60–79 years), using the corresponding proportions in the Zhongshan negative-colonoscopy internal test cohort as fixed reference weights. CIs for MAE and their difference were estimated using 5,000 bootstrap resampling iterations at the examination level within each cohort. Frame-number sensitivity retained patients aged 20--79 years and a normal-examination indicator. Each bag size $K=5,10,\ldots,100$ included 3,269 examinations, with one prediction set per $K$ and seed 42. Sampling used replacement only when fewer than $K$ frames were available.

\noindent\textbf{Cross-sectional associations.} Calibrated \(\Delta\mathrm{Age}\) was summarized by the median and interquartile range (IQR) within each diagnostic category among participants aged 20--79 years. Differences in group medians relative to the negative-colonoscopy reference group were reported in years. We adjusted the two-sided Mann–Whitney \(U\)-test \(P\) values across the eight disease–reference comparisons using the Benjamini–Hochberg procedure.

\noindent\textbf{Multivariable Cox regression.} Longitudinal analyses used the Zhongshan cohorts. Follow-up time was measured from the three-year landmark by subtracting 1,095 days from the recorded interval to outcome detection or censoring; only observations with positive remaining follow-up were included. Analyses used complete cases for baseline age, sex, calibrated \(\Delta\mathrm{Age}\), follow-up time and the relevant outcome. For each endpoint, a Cox proportional hazards model included baseline chronological age, sex and continuous \(\Delta\mathrm{Age}\). Tied event times were handled using Efron’s method. HRs and CIs were obtained by exponentiating coefficients and their Wald confidence limits. Two-sided coefficient \(P\) values were calculated using Wald tests.

\noindent\textbf{Kaplan–Meier analyses.} Participants were classified as having accelerated or decelerated phenotypes according to baseline \(\Delta\mathrm{Age}\). For each endpoint, cumulative detection probabilities were estimated as \(1-\hat{S}(t)\), where \(\hat{S}(t)\) is the Kaplan–Meier estimate of remaining free of a recorded positive finding, with time measured from the three-year landmark. Between-group differences were assessed using the log-rank test, with \(P\) values calculated from a chi-squared distribution with one degree of freedom. HRs comparing accelerated with decelerated phenotypes were estimated separately using univariable Cox proportional hazards models containing the binary phenotype indicator.

\noindent\textbf{Restricted cubic-spline analyses.} The shape of the association between calibrated \(\Delta\mathrm{Age}\) and subsequent outcome detection was examined using Cox proportional hazards models adjusted for baseline chronological age and sex. Three nested models were fitted to the same endpoint-specific sample: an age-and-sex model, a model additionally including a linear \(\Delta\mathrm{Age}\) term, and a model including the spline terms. Overall association was assessed by comparing the spline and age-and-sex models using a partial-likelihood ratio test with four degrees of freedom. Nonlinearity was assessed by comparing the spline and linear models using a partial-likelihood ratio test with three degrees of freedom. \(P_{\mathrm{linear}}\) was obtained from the two-sided Wald test of the \(\Delta\mathrm{Age}\) coefficient in the separate linear model.

\section{Data availability}

The main data supporting the findings of this study are available within the article and Supplementary Information. The public datasets can be accessed through the following web links: \href{https://plus.figshare.com/articles/media/REAL-colon_dataset/22202866}{REAL-COLON}. The large-scale clinical pretraining datasets are not publicly available owing to patient privacy constraints. Access to these restricted colonoscopy reports for non-commercial use may be granted upon reasonable request to corresponding S.W. (shuowang@fudan.edu.cn). All requests will be reviewed and are subject to a formal data sharing agreement, consent from each participating medical centre and ethics approval.

\section{Code availability}

The model weight and code for model training and evaluation will be publicly available at Github: \href{https://github.com/lsy2006/GutAge}{GutAge} and \href{https://github.com/lsy2006/GutAgeDiff}{GutAgeDiff}. An accompanying project website provides interactive demonstrations of GutAge estimation and age-conditioned image editing at \url{http://gut-age.miccai.cloud/}.

\section*{Acknowledgements}
We thank Dr Peiyao Fu for comments on the selection of keywords for case identification and Mr Te Luo and Mr Zhuoqi Wang for assistance with data collection.

\section*{AI use declaration}

The authors used OpenAI Codex to assist with language editing and literature searches. The authors reviewed and verified the content and take full responsibility for the final manuscript.

\clearpage
%% BioMed_Central_Bib_Style_v1.01

\clearpage

\end{document}